\documentclass[journal,twoside]{IEEEtran}
\usepackage{cite}
\usepackage{amsthm} 
\newtheorem{proposition}{Proposition}
\newtheorem{lemma}{Lemma}
\newtheorem{definition}{Definition}
\newtheorem{theorem}{Theorem}
\newtheorem{corollary}{Corollary}
\newtheorem{remark}{Remark}
\usepackage{amsmath,amssymb,amsfonts}
\usepackage{algorithm}
\usepackage{algpseudocode}
\newtheorem{property}{Property}
\algnewcommand{\parState}[1]{%
  \State\parbox[t]{\dimexpr\linewidth-\algorithmicindent}{#1}}
\usepackage{tabularx} 
\usepackage{makecell} 
\usepackage{tikz}
\usepackage{graphicx}
\usepackage[
    left=1.6cm,
    right=1.6cm,
    top=1.8cm,
    bottom=1.8cm
]{geometry}
\definecolor{dpblue}{RGB}{56,87,121}
\definecolor{dpred}{RGB}{181,65,65}

\usepackage[hidelinks,colorlinks=true, citecolor=red, linkcolor=blue, urlcolor=blue]{hyperref}
\usepackage{graphicx} 
\usepackage{orcidlink}
\usepackage{booktabs}   
\usepackage{multirow}   

\makeatletter

\usepackage{textcomp}
\def\BibTeX{{\rm B\kern-.05em{\sc i\kern-.025em b}\kern-.08em
    T\kern-.1667em\lower.7ex\hbox{E}\kern-.125emX}}
\begin{document}
\raggedbottom

\title{Power Flexibility Aggregation of Distributed Energy Resources via Deformed Polytopes}

\author{%
Danyang Xu\textsuperscript{\scalebox{1.75}{\orcidlink{0009-0000-6070-2168}}},~\IEEEmembership{Graduate Student Member,~IEEE}, 
Zeyu Liu\textsuperscript{\scalebox{1.75}{\orcidlink{0000-0003-3742-765X}}},~\IEEEmembership{Member,~IEEE}, 
Kai Hou\textsuperscript{\scalebox{1.75}{\orcidlink{0000-0003-3899-412X}}},~\IEEEmembership{Senior Member,~IEEE},
\\ 
Hongjie Jia\textsuperscript{\scalebox{1.75}{\orcidlink{0000-0003-2907-2895}}},~\IEEEmembership{Senior Member,~IEEE},
Xiaodan Yu\textsuperscript{\scalebox{1.75}{\orcidlink{0000-0001-6423-4357}}},~\IEEEmembership{Member,~IEEE},
and Lewei Zhu\textsuperscript{\scalebox{1.75}{\orcidlink{0000-0002-8628-9735}}}%
\thanks{
This work was supported by the National Natural Science Foundation of China under Grant Nos. 52507137 and 52622706.
\textit{(Corresponding author: Zeyu Liu; e-mail: tjulzy@tju.edu.cn)}}
\thanks{Danyang Xu,  Zeyu Liu, Kai Hou, Hongjie Jia, and Xiaodan Yu are with the State Key Laboratory of Smart Power Distribution Equipment and System, Tianjin University, Tianjin 300072, China (e-mail: danyangxu@tju.edu.cn; tjulzy@tju.edu.cn; khou@tju.edu.cn;  hjjia@tju.edu.cn; yuxd@tju.edu.cn).}
\thanks{Lewei Zhu is with the Maritime College, Tianjin University of Technology, Tianjin 300384, China (e-mail: zhulewei@tju.edu.cn).}%
}

\IEEEaftertitletext{\vspace{-2.5em}}  
\maketitle

\setlength{\abovedisplayskip}{2pt}
\setlength{\belowdisplayskip}{2pt}
\setlength{\abovedisplayshortskip}{2pt}
\setlength{\belowdisplayshortskip}{2pt}
\setlength{\jot}{2pt}

\begin{abstract}
Accurately and efficiently characterizing the aggregate flexibility of heterogeneous distributed energy resources (DERs) is essential for power system operation. To this end, this paper proposes a deformed polytope-based flexibility aggregation method, which allows asymmetric deformations of individual flexibility sets within a common deformation family while enabling exact Minkowski summation of the reshaped sets through algebraic addition of their right-hand-side (RHS) vectors. We first formulate a joint aggregate volume maximization problem and derive a linear reformulation of the deformation-cone constraints. Subsequently, to accommodate a broader class of DERs with energy dissipation and lossy bidirectional operation, we derive an exact projection of individual flexibility sets onto the net power space and  reduce an exponentially large set of physical containment
constraints to an equivalent compact linear formulation. Furthermore, an analytical expression for the aggregate volume is derived, enabling its direct maximization rather than independent maximization of individual polytope volumes. Finally, the joint aggregation problem is exactly reformulated as a second-order cone program (SOCP). Numerical results demonstrate the approximation accuracy and computational efficiency of the proposed method.
\end{abstract}

\begin{IEEEkeywords}
Distributed energy resources,  flexibility aggregation, deformed polytopes.
\end{IEEEkeywords}

\section{Introduction}
\label{sec:introduction}
\IEEEPARstart{T}{he} growing demand for power system decarbonization has driven the widespread deployment of distributed energy resources (DERs) in distribution networks, whose controllable flexibility can be leveraged to support power system operation \cite{mukhi2026exact}. However, the large number and small individual capacities of DERs make direct device-level coordination challenging. Consequently, how to accurately and efficiently characterize their aggregate flexibility has become an important research topic in recent years \cite{dong2026federated}.

From a geometric perspective, the power flexibility of a DER
can be represented by a polytope comprising all admissible
power trajectories, and the aggregate flexibility set is
given by the Minkowski sum of individual flexibility sets.
However, exact Minkowski summation of high-dimensional polytopes
is generally computationally intractable, motivating various
approximation methods.
While outer approximations~\cite{barot2017concise,wen2022aggregate,xuDecisionFocusedAggregatedFeasible2026} are computationally efficient,
they may contain infeasible power trajectories.
In contrast, inner approximations guarantee disaggregation
feasibility and are therefore preferred for practical
dispatch applications.

Early studies construct inner approximations by fitting simple geometric shapes, such as boxes~\cite{chen2020aggregate}, ellipsoids~\cite{cui2021network}, and zonotopes~\cite{muller2019aggregation}, within the exact aggregate flexibility set. However, their restricted geometries may result in substantial flexibility losses, particularly for heterogeneous DERs with pronounced intertemporal coupling. 
To improve approximation accuracy, homothetic transformation-based methods approximate individual flexibility sets by scaling and
translating a common reference polytope
\cite{zhao2017geometric,yi2021aggregate,jian2024analytical}. However, when aggregating DERs with heterogeneous flexibility dimensions, such as electric vehicles (EVs) with different arrival and departure times, these methods may suffer from dimensional
collapse~\cite{liu2026preference}, leading to substantial flexibility losses.
Affine transformations of the reference polytope further improve approximation accuracy by allowing greater geometric freedom~\cite{altaha2025efficient,liuLeveragingTimeCausalState2025,zhang2025two}. However, existing methods typically focus on DERs whose
flexibility can be directly represented in a single power space, such as lossless energy storage~\cite{altaha2025efficient} and HVAC systems~\cite{liuLeveragingTimeCausalState2025}, or introduce
separate charging and discharging power dimensions~\cite{zhang2025two}.
The latter not only increases the computational burden
but also introduces a mismatch between the optimization
objective and practical dispatch requirements, as distribution
networks are primarily concerned with net power flexibility
rather than separate charging and discharging capabilities.
Maximizing a volume surrogate in the joint charging and
discharging power space does not necessarily maximize
the aggregate flexibility volume in the net power space.

Another line of research interprets flexibility aggregation as a polyhedral projection problem. Existing solutions typically follow an iterative two-step procedure: identifying infeasible points within the candidate polytope and tightening its boundaries until a valid inner approximation is obtained~\cite{wang2021aggregate,wen2024improved,xu2026aggregate}. However, repeatedly solving mixed-integer linear programming (MILP) problems can be computationally prohibitive for multi-period aggregation of large-scale DERs. Although linear programming (LP)-based projection approximation methods have also been developed~\cite{li2026projection,liu2026preference,zhao2016extracting}, the resulting LP formulations remain large-scale. These computational limitations hinder the applicability of
existing projection-based methods to large-scale multi-period
DER aggregation.

To address the limitations of existing methods, this paper
proposes a deformed polytope (DP)-based flexibility aggregation
method for DERs. The main contributions
are summarized as follows:

\begin{enumerate}
    \item \textbf{Enhanced Geometric Adaptability:}
    The proposed method reshapes individual flexibility
    sets within a common deformation family, thereby
    enabling aggregation through exact algebraic summation
    of their right-hand-side (RHS) vectors. Compared with conventional box- and zonotope-based
    methods \cite{chen2020aggregate,cui2021network,
    muller2019aggregation}, DP provides greater geometric
    adaptability by allowing asymmetric deformations.
    Compared with homothetic transformation-based methods
    \cite{zhao2017geometric,yi2021aggregate,jian2024analytical},
    DP better accommodates flexibility sets of heterogeneous
    dimensions without suffering from dimensional collapse.

    \item \textbf{Broad Model Applicability:}
    Compared with affine transformation-based methods~\cite{altaha2025efficient,liuLeveragingTimeCausalState2025,zhang2025two},
    the proposed method can directly characterize the flexibility
    of a broader class of DERs in the net power space, including
    those with energy dissipation and lossy bidirectional operation.
    We derive an exact projection of individual flexibility
    sets onto the net power space and exploit the structural
    properties of deformed polytopes to exactly reformulate
    an exponentially large set of physical containment
    constraints into a compact linear formulation whose size
    grows only linearly with the number of time periods.

    \item \textbf{Analytical Aggregate Volume:}
    Rather than independently optimizing individual
    flexibility sets or employing volume surrogates~\cite{altaha2025efficient},
    the proposed method directly maximizes the aggregate
    polyhedral volume, thereby exploiting the complementary
    flexibility among heterogeneous DERs.
     An analytical expression for the aggregate volume and its
    exact conic reformulation are derived, enabling the joint
    aggregation problem to be formulated as a second-order
    cone program (SOCP).
    
\end{enumerate}

The remainder of this paper is organized as follows. Section \ref{sec:preliminaries} introduces the mathematical preliminaries. Section \ref{sec:aggregation} presents the proposed deformed polytope-based aggregation method and its  reformulation. Section \ref{sec:experiments} provides numerical case studies to validate the effectiveness of the proposed method. Finally, Section \ref{sec:conclusion} concludes the paper.

\section{Preliminaries}
\label{sec:preliminaries}

\subsection{Generalized DER Model}
\label{subsec:storage_model}

Consider a cluster of $N$ DERs over a  time
horizon $\mathcal{T}=\{1,\ldots,T\}$ with a time
interval of $\Delta t$. We adopt a generalized
intertemporal DER operation model that accounts
for energy dissipation and charging/discharging losses.
The generalized operation model of DER $i$ is formulated as
\begin{subequations}
\label{eq:der_model}
\allowdisplaybreaks[4]
\begin{gather}
    p_{i,t}=c_{i,t}-d_{i,t},
    \label{eq:der_net_power}\\
    0\leq c_{i,t}\leq\chi_{i,t}C_{i,t},
    \label{eq:der_charging_limits}\\
    0\leq d_{i,t}\leq\chi_{i,t}D_{i,t},
    \label{eq:der_discharging_limits}\\
    E_{i,t}=\alpha_{i,t}E_{i,t-1}
    +\Delta t\left(
    \eta_{i,t}^{\rm c}c_{i,t}
    -\frac{d_{i,t}}{\eta_{i,t}^{\rm d}}
    \right),
    \label{eq:der_energy_dynamics}\\
    \underline{E}_{i,t}\leq E_{i,t}\leq\overline{E}_{i,t}.
    \label{eq:der_energy_limits}
\end{gather}
\end{subequations}
where $p_{i,t}$ denotes the net power consumption of DER $i$
at time $t$; $c_{i,t}$ and $d_{i,t}$ denote the charging and
discharging powers, respectively; $C_{i,t}$ and $D_{i,t}$
are the corresponding maximum power limits;
$\chi_{i,t}$ is a binary availability parameter, taking
a value of one when DER $i$ is available and zero otherwise;
$E_{i,t}$ denotes the energy state, with lower and upper
bounds $\underline{E}_{i,t}$ and $\overline{E}_{i,t}$,
respectively; $\alpha_{i,t}\in[0,1]$ is the energy retention
factor; and $\eta_{i,t}^{\rm c},\eta_{i,t}^{\rm d}\in(0,1]$
are the charging and discharging efficiencies, respectively.

The individual flexibility set of DER $i$ is defined
as the projection of \eqref{eq:der_model} onto the
net power space:
\begin{equation}
\label{eq:individual_flexibility}
    \mathcal{P}_i :=
    \left\{
    \boldsymbol{p}_i\in\mathbb{R}^{T}:
    \exists\,(\boldsymbol{c}_i,\boldsymbol{d}_i,
    \boldsymbol{E}_i)
    \text{ satisfying } \eqref{eq:der_model}
    \right\}.
\end{equation}

\subsection{Flexibility Aggregation Formulation}
\label{subsec:aggregation_problem}

The aggregate flexibility set of independent DERs is
given by the Minkowski sum of their individual
flexibility sets:
\begin{equation}
\label{eq:exact_aggregate_set}
    \mathcal{P}^{\rm agg}
    =\bigoplus_{i=1}^{N}\mathcal{P}_i
    =\left\{
    \sum_{i=1}^{N}\boldsymbol{p}_i:
    \boldsymbol{p}_i\in\mathcal{P}_i,\ \forall i
    \right\}.
\end{equation}

Computing the explicit representation of
$\mathcal{P}^{\rm agg}$ is generally intractable due to
the rapidly increasing complexity of polyhedral
Minkowski summation.

\subsection{Deformed Polytopes}
\label{subsec:deformed_polytopes}

Before presenting the proposed aggregation method,
we introduce several fundamental concepts in
polyhedral geometry.

\begin{definition}[Support Function]
\label{def:support_function}
For a nonempty compact convex set
$\mathcal{X}\subseteq\mathbb{R}^{m}$,
its support function is defined as
\begin{equation}
\label{eq:support_function}
    h_{\mathcal{X}}(\boldsymbol{a})
    :=\max_{\boldsymbol{x}\in\mathcal{X}}
    \boldsymbol{a}^{\top}\boldsymbol{x},
    \quad \boldsymbol{a}\in\mathbb{R}^{m}.
\end{equation}
\end{definition}

\begin{property}[Properties of Support Functions]
\label{prop:support_properties}
For two nonempty compact convex sets
$\mathcal{X}$ and $\mathcal{Y}$,
the following properties hold:
\begin{subequations}
\label{eq:support_properties}
\begin{gather}
    h_{\mathcal{X}\oplus\mathcal{Y}}(\boldsymbol{a})
    =
    h_{\mathcal{X}}(\boldsymbol{a})
    +h_{\mathcal{Y}}(\boldsymbol{a}),
    \label{eq:support_additivity}\\
    \mathcal{X}\subseteq\mathcal{Y}
    \iff
    h_{\mathcal{X}}(\boldsymbol{a})
    \leq h_{\mathcal{Y}}(\boldsymbol{a}),
    \quad\forall\boldsymbol{a}.
    \label{eq:support_containment}
\end{gather}
\end{subequations}
\end{property}

\begin{definition}[Normal Cone and Normal Fan]
\label{def:normal_fan}
For a polytope $\mathcal{X}$ and any of its
nonempty faces $\mathcal{F}$, the associated
normal cone is defined as
\begin{equation}
\label{eq:normal_cone}
    \mathcal{N}_{\mathcal{X}}(\mathcal{F})
    :=
    \left\{
    \boldsymbol{a}:
    \mathcal{F}\subseteq
    \arg\max_{\boldsymbol{x}\in\mathcal{X}}
    \boldsymbol{a}^{\top}\boldsymbol{x}
    \right\}.
\end{equation}
The collection of all such normal cones constitutes
the normal fan of $\mathcal{X}$, denoted by
$\mathfrak{N}(\mathcal{X})$.
\end{definition}

\begin{definition}[Coarsening of Normal Fans]
\label{def:fan_coarsening}
A normal fan $\mathfrak{N}_1$ is a coarsening of
$\mathfrak{N}_0$ if every cone in $\mathfrak{N}_0$
is contained in some cone of $\mathfrak{N}_1$.
\end{definition}

\begin{definition}[Deformed Polytope]
\label{def:deformed_polytope}
A polytope $\mathcal{X}$ is called a deformation
of a reference polytope $\mathcal{X}_0$ if its
normal fan $\mathfrak{N}(\mathcal{X})$ is a
coarsening of $\mathfrak{N}(\mathcal{X}_0)$.
Equivalently, $h_{\mathcal{X}}$ is linear over
each cone of $\mathfrak{N}(\mathcal{X}_0)$.
\end{definition}

\begin{definition}[Deformation Family]
\label{def:deformation_family}
Given a reference polytope $\mathcal{X}_0$,
the family of all its deformed polytopes is defined as
\begin{equation}
\label{eq:deformation_family}
    \operatorname{Def}(\mathcal{X}_0)
    :=
    \left\{
    \mathcal{X}:
    \mathfrak{N}(\mathcal{X})
    \text{ coarsens }
    \mathfrak{N}(\mathcal{X}_0)
    \right\}.
\end{equation}
\end{definition}

\begin{figure}[!htbp]
\centering
\resizebox{\columnwidth}{!}{%
\begin{tikzpicture}[
    every node/.style={font=\footnotesize},
    polytope/.style={
        draw=dpblue,
        fill=dpblue!8,
        line width=0.9pt
    },
    fanray/.style={
        draw=dpblue,
        line width=0.8pt
    },
    redundant/.style={
        draw=gray,
        densely dashed,
        line width=0.6pt
    },
    newray/.style={
        draw=dpred,
        line width=1.2pt
    }
]

\begin{scope}
    \node at (0,1.45) {(a) Reference};

    \draw[polytope]
        (-1,-1)--(1,-1)--(1,0.4)
        --(0.4,1)--(-1,1)--cycle;

    \draw[redundant]
        (-1.23,-0.77)--(-0.77,-1.23);

    \node at (0,0) {$\mathcal{X}_0$};

    \begin{scope}[yshift=-2.65cm]
        \draw[gray,thin] (0,0) circle (0.9);

        \foreach \ang in {0,45,90,180,270}{
            \draw[fanray] (0,0)--(\ang:0.9);
        }

        \draw[redundant] (0,0)--(225:0.9);
        \fill[dpblue] (0,0) circle (1pt);
    \end{scope}

    \node at (0,-3.85)
        {$\mathfrak{N}(\mathcal{X}_0)$};
\end{scope}

\begin{scope}[xshift=2.8cm]
    \node at (0,1.45) {(b) Deformation};

    \draw[polytope]
        (-1.1,-0.8)--(1.1,-0.8)
        --(1.1,0.8)--(-1.1,0.8)--cycle;

    \draw[redundant]
        (0.87,1.03)--(1.33,0.57);
    \draw[redundant]
        (-1.33,-0.57)--(-0.87,-1.03);

    \node at (0,0) {$\mathcal{X}_1$};

    \begin{scope}[yshift=-2.65cm]

        \fill[dpblue!15]
            (0,0)--(0:0.9)
            arc[start angle=0,
                end angle=90,
                radius=0.9]--cycle;

        \draw[gray,thin] (0,0) circle (0.9);

        \foreach \ang in {0,90,180,270}{
            \draw[fanray] (0,0)--(\ang:0.9);
        }

        \foreach \ang in {45,225}{
            \draw[redundant] (0,0)--(\ang:0.9);
        }

        \fill[dpblue] (0,0) circle (1pt);
    \end{scope}

    \node at (0,-3.85)
        {$\mathcal{X}_1
        \in\operatorname{Def}(\mathcal{X}_0)$};
\end{scope}

\begin{scope}[xshift=5.6cm]
    \node at (0,1.45) {(c) Not a deformation};

    \draw[polytope]
        (-0.4,-1)--(1,-1)--(1,0.4)
        --(0.4,1)--(-1,1)--(-1,-0.4)--cycle;

    \draw[newray] (-1,-0.4)--(-0.4,-1);

    \node at (0,0) {$\mathcal{X}_2$};

    \begin{scope}[yshift=-2.65cm]

        \fill[dpred!10]
            (0,0)--(180:0.9)
            arc[start angle=180,
                end angle=270,
                radius=0.9]--cycle;

        \draw[gray,thin] (0,0) circle (0.9);

        \foreach \ang in {0,45,90,180,270}{
            \draw[fanray] (0,0)--(\ang:0.9);
        }

        \draw[newray] (0,0)--(225:0.9);

        \fill[dpblue] (0,0) circle (1pt);
    \end{scope}

    \node at (0,-3.85)
        {$\mathcal{X}_2
        \notin\operatorname{Def}(\mathcal{X}_0)$};
\end{scope}

\end{tikzpicture}
}
\caption{Illustration of three polytopes sharing an
identical LHS matrix but possessing different normal fans.
The upper panels show the polytopes, while the lower
disks depict their corresponding normal fans restricted
to the unit disk. Each sector represents a region of
objective coefficient vectors sharing a common optimal
vertex. A deformation allows normal cones to merge,
whereas the activation of a redundant constraint may
subdivide an existing normal cone.}
\label{fig:deformed_polytopes}
\end{figure}
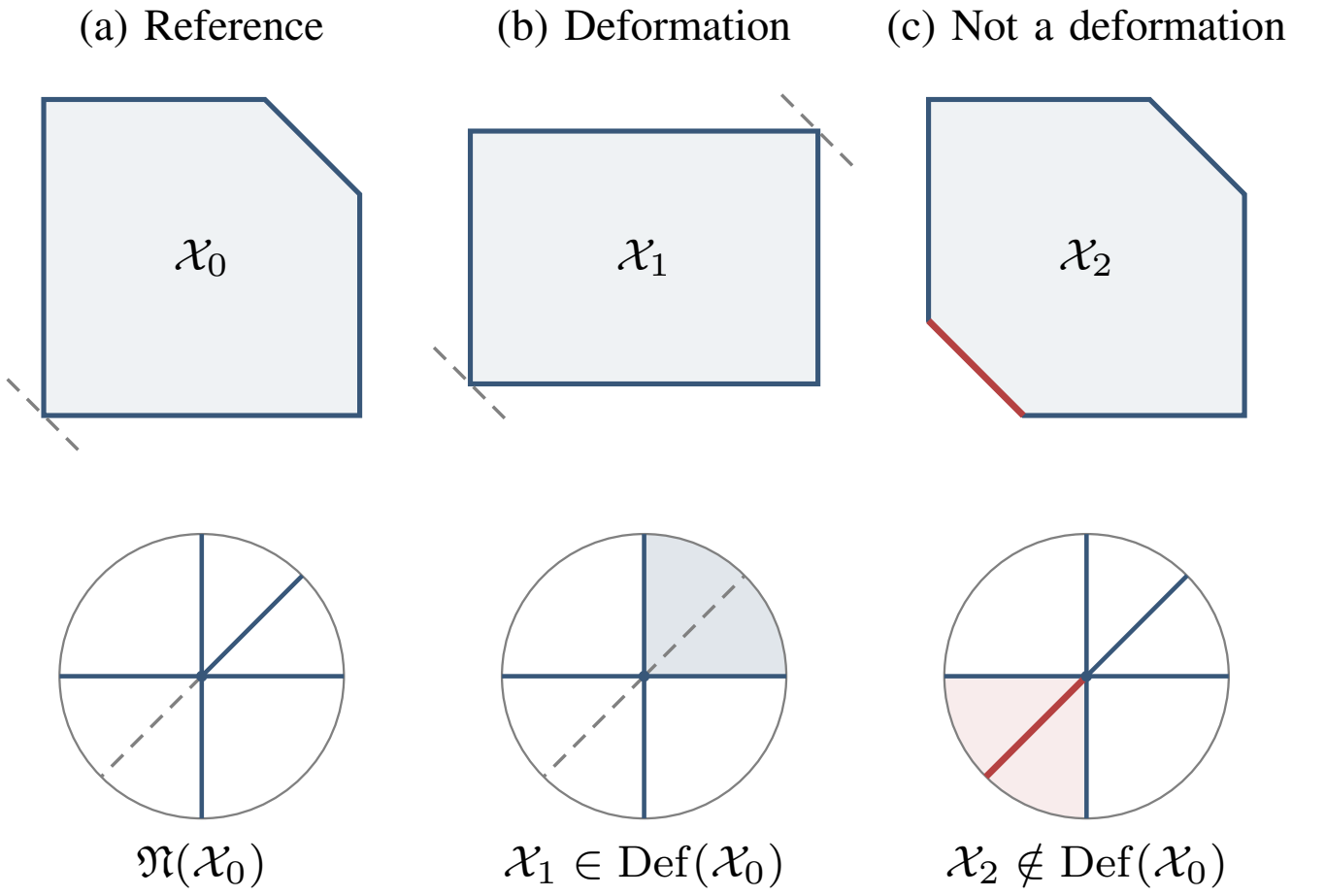

As illustrated in Fig.~\ref{fig:deformed_polytopes},
$\mathcal{X}_1$ is a deformation of $\mathcal{X}_0$
since its normal fan is a coarsening of that of
$\mathcal{X}_0$.
In contrast, $\mathcal{X}_2$ introduces a new
normal ray and therefore does not belong to
$\operatorname{Def}(\mathcal{X}_0)$.

\begin{definition}[Deformation Cone]
\label{def:deformation_cone}
Given a full-dimensional reference polytope
\begin{equation}
\label{eq:reference_polytope}
    \mathcal{X}_0
    =\{\boldsymbol{x}\in\mathbb{R}^{m}:
    \boldsymbol{A}\boldsymbol{x}
    \leq\boldsymbol{b}_0\},
\end{equation}
where $\boldsymbol{A}\in\mathbb{R}^{K\times m}$,
its deformation cone in the RHS parameter space
is defined as
\begin{equation}
\label{eq:deformation_cone}
    \mathcal{C}(\mathcal{X}_0)
    :=
    \left\{
    \boldsymbol{b}_{\mathcal{X}}\in\mathbb{R}^{K}:
    \mathcal{X}\in\operatorname{Def}(\mathcal{X}_0)
    \right\},
\end{equation}
where $b_{\mathcal{X},j}
=h_{\mathcal{X}}(\boldsymbol{a}_j)$,
$j=1,\ldots,K$.
\end{definition}

The deformation cone $\mathcal{C}(\mathcal{X}_0)$
is a convex polyhedral cone that characterizes all
admissible RHS vectors associated with
the common left-hand side (LHS) matrix $\boldsymbol{A}$.

\begin{property}[Common H-Representation {\cite{padrol2023deformation}}]
\label{prop:common_h_representation}
Any polytope $\mathcal{X}\in\operatorname{Def}(\mathcal{X}_0)$
admits the following H-representation:
\begin{equation}
\label{eq:common_h_representation}
    \mathcal{X}
    =\{\boldsymbol{x}:
    \boldsymbol{A}\boldsymbol{x}
    \leq\boldsymbol{b}_{\mathcal{X}}\}.
\end{equation}
\end{property}

\begin{property}[RHS Additivity {\cite{padrol2023deformation}}]
\label{prop:rhs_additivity}
For any $\mathcal{X},\mathcal{Y}
\in\operatorname{Def}(\mathcal{X}_0)$
and $\lambda,\mu\geq0$, it holds that
\begin{equation}
\label{eq:deformation_rhs_additivity}
\begin{aligned}
    &\lambda\mathcal{X}\oplus\mu\mathcal{Y}
    =\{\boldsymbol{x}:
    \boldsymbol{A}\boldsymbol{x}
    \leq\lambda\boldsymbol{b}_{\mathcal{X}}
    +\mu\boldsymbol{b}_{\mathcal{Y}}\}
    \in\operatorname{Def}(\mathcal{X}_0).
\end{aligned}
\end{equation}
\end{property}

\begin{remark}
\label{rem:rhs_additivity_condition}
Sharing an identical LHS matrix does not necessarily
guarantee RHS additivity. In general, for two polytopes
$\mathcal{X}=\{\boldsymbol{x}:\boldsymbol{A}\boldsymbol{x}
\leq\boldsymbol{b}_{\mathcal{X}}\}$ and
$\mathcal{Y}=\{\boldsymbol{x}:\boldsymbol{A}\boldsymbol{x}
\leq\boldsymbol{b}_{\mathcal{Y}}\}$, only the following
inclusion is guaranteed:
\begin{equation}
\label{eq:general_rhs_additivity}
    \mathcal{X}\oplus\mathcal{Y}
    \subseteq
    \{\boldsymbol{x}:\boldsymbol{A}\boldsymbol{x}
    \leq\boldsymbol{b}_{\mathcal{X}}
    +\boldsymbol{b}_{\mathcal{Y}}\}.
\end{equation}
\end{remark}

\section{Deformed Polytope-Based Aggregation }
\label{sec:aggregation}

\subsection{Overview of the Aggregation Framework}
\label{subsec:aggregation_framework}

The exact computation of the Minkowski sum in
\eqref{eq:exact_aggregate_set} is generally intractable.
Motivated by the properties of deformed polytopes
introduced in Section~\ref{subsec:deformed_polytopes},
we aim to develop an efficient aggregation framework
by reshaping the individual flexibility sets of DERs
into deformations of a common reference polytope,
thereby enabling aggregation through algebraic summation
of their RHS vectors.

\subsection{Reference Polytope}
\label{subsec:reference_polytope}

The operational flexibility of DERs is characterized by
both individual-period power limits and intertemporal
energy constraints. For a net power trajectory
$\boldsymbol{p}$, the cumulative energy exchanged over
any consecutive interval $[s,t]$ is given by
$\Delta t\sum_{k=s}^{t}p_k$.

To capture such intertemporal coupling, we construct
the reference polytope by imposing upper and lower
bounds on the cumulative net power over all consecutive
time intervals:
\begin{equation}
\label{eq:reference_h_representation}
\mathcal{X}_0=
\left\{
\boldsymbol{p}\in\mathbb{R}^{T}:
-b_{s,t}^{0}\leq
\sum_{k=s}^{t}p_k
\leq b_{s,t}^{0},
\ \forall 1\leq s\leq t\leq T
\right\},
\end{equation}
where the reference RHS is specified as
\begin{equation}
\label{eq:reference_rhs}
    b_{s,t}^{0}
    =t-s+1+\mathbb{I}_{\{s>1\}}
    +\mathbb{I}_{\{t<T\}},
\end{equation}
and $\mathbb{I}_{\{\cdot\}}$ denotes the indicator
function.

Consequently, the reference polytope can be expressed
in the standard H-representation as
\begin{equation}
\label{eq:reference_standard_h}
    \mathcal{X}_0
    =\{\boldsymbol{p}:
    \boldsymbol{A}\boldsymbol{p}
    \leq\boldsymbol{b}_0\},
\end{equation}
where $\boldsymbol{A}\in\mathbb{R}^{T(T+1)\times T}$.

\begin{proposition}[Irredundancy of the Reference Polytope]
\label{prop:reference_irredundancy}
Every inequality in \eqref{eq:reference_h_representation}
defines a facet of $\mathcal{X}_0$.
Consequently, $\mathcal{X}_0$ has exactly $T(T+1)$
facets, and its H-representation in
\eqref{eq:reference_standard_h} is irredundant.
\end{proposition}

\begin{remark}[Construction of the Reference Polytope]
\label{rem:reference_rhs}
The reference polytope $\mathcal{X}_0$ is constructed
solely based on the number of time periods $T$,
independently of the individual DER models.
Its construction requires neither clustering of DERs
nor averaging of their individual model parameters~\cite{jian2024analytical}.
The heterogeneity of DERs is accommodated through
the subsequent optimization of their RHS vectors.
\end{remark}


\subsection{Aggregation Problem Formulation}
\label{subsec:flexibility_reshaping}

Given the reference polytope $\mathcal{X}_0$,
we reshape the individual flexibility set
$\mathcal{P}_i$ of each DER into a deformed polytope
by optimizing its RHS vector $\boldsymbol{b}_i$:
\begin{equation}
\label{eq:individual_deformed_polytope}
    \mathcal{Q}_i(\boldsymbol{b}_i)
    :=
    \{\boldsymbol{p}_i\in\mathbb{R}^{T}:
    \boldsymbol{A}\boldsymbol{p}_i
    \leq\boldsymbol{b}_i\}.
\end{equation}

We then aim to maximize the volume of the aggregate
flexibility set, subject to two conditions for each
reshaped polytope: (i) the deformation-cone constraint,
which ensures exact RHS additivity, and (ii) the
physical containment constraint, which guarantees
an inner approximation of the original flexibility set.
Accordingly, the joint optimization problem is
formulated as follows:
\begin{subequations}
\label{eq:joint_aggregation_problem}
\begin{align}
    \max_{\{\boldsymbol{b}_i\}_{i=1}^{N}}
    \quad&
    \operatorname{Vol}_T
    \left(
    \bigoplus_{i=1}^{N}
    \mathcal{Q}_i(\boldsymbol{b}_i)
    \right)
    \label{eq:aggregation_objective}\\
    \text{s.t.}\quad&
    \boldsymbol{b}_i\in\mathcal{C}(\mathcal{X}_0),
    \quad\forall i,
    \label{eq:deformation_constraint}\\
    &
    \mathcal{Q}_i(\boldsymbol{b}_i)
    \subseteq\mathcal{P}_i,
    \quad\forall i.
    \label{eq:physical_containment}
\end{align}
\end{subequations}
where $\operatorname{Vol}_T(\cdot)$ denotes the
$T$-dimensional volume.

\subsection{Reformulation of the Deformation-Cone Constraint}
\label{subsec:deformation_cone_characterization}

To reformulate the deformation-cone constraint
\eqref{eq:deformation_constraint}, we first
characterize the normal fan of the reference
polytope and derive an equivalent set of linear
constraints in the RHS space. We then eliminate
the equality constraints to obtain a compact
reformulation.

\subsubsection{Reference Normal Fan}
\label{subsubsec:reference_normal_fan}

Consider the following zonotope represented as
a Minkowski sum of line segments
\cite{padrol2025deformed}:
\begin{equation}
\label{eq:reference_zonotope}
\begin{aligned}
    \mathcal{Z}_0
    =&\bigoplus_{t=1}^{T}
    [-\boldsymbol{e}_t,\boldsymbol{e}_t]
    \oplus\bigoplus_{t=1}^{T-1}
    [-(\boldsymbol{e}_t-\boldsymbol{e}_{t+1}),
    \boldsymbol{e}_t-\boldsymbol{e}_{t+1}],
\end{aligned}
\end{equation}
where $\boldsymbol{e}_t$ denotes the $t$th standard
basis vector in $\mathbb{R}^{T}$.

By Property~\ref{prop:support_properties},
its support function is given by
\begin{equation}
\label{eq:reference_support}
    h_{\mathcal{Z}_0}(\boldsymbol{a})
    =
    \sum_{t=1}^{T}|a_t|
    +\sum_{t=1}^{T-1}|a_t-a_{t+1}|.
\end{equation}

Since the linear regions of
\eqref{eq:reference_support} are determined by
the signs of $a_t$ and $a_t-a_{t+1}$,
the normal fan of $\mathcal{Z}_0$ is induced
by the hyperplanes
\begin{equation}
\label{eq:reference_fan_hyperplanes}
    a_t=0,\quad a_t=a_{t+1},
\end{equation}
where the second equality applies to $t<T$.

Each one-dimensional cone of this normal fan
corresponds to a single contiguous block of
equal nonzero coordinates, with all remaining
coordinates fixed at zero. Hence, its rays are
precisely generated by
$\pm\boldsymbol{1}_{[s,t]}$ for all
$1\leq s\leq t\leq T$, where
$\boldsymbol{1}_{[s,t]}$ denotes the indicator
vector of interval $[s,t]$.

Evaluating \eqref{eq:reference_support} along
these directions yields
\begin{equation}
\label{eq:reference_support_rhs}
    h_{\mathcal{Z}_0}(\pm\boldsymbol{1}_{[s,t]})
    =b_{s,t}^{0}.
\end{equation}

Since the rays of the normal fan correspond
one-to-one to the facet normals, we have
$\mathcal{Z}_0=\mathcal{X}_0$, which also
establishes the irredundancy of
\eqref{eq:reference_h_representation}.
Accordingly, a polytope belongs to
$\operatorname{Def}(\mathcal{X}_0)$ if and only
if its support function is linear over each
cone induced by
\eqref{eq:reference_fan_hyperplanes}.

\subsubsection{Linear Reformulation in the RHS Space}
\label{subsubsec:rhs_characterization}

For notational simplicity, the DER index $i$
is temporarily omitted.
Let the RHS vector
$\boldsymbol{b}\in\mathbb{R}^{T(T+1)}$
consist of the upper and negative lower bounds,
$U_{s,t}$ and $-L_{s,t}$, respectively.
The corresponding polytope is expressed as
\begin{equation}
\label{eq:rhs_polytope}
\begin{aligned}
    \mathcal{Q}(\boldsymbol{b})
    :=\bigg\{
    \boldsymbol{p}\in\mathbb{R}^{T}:
    L_{s,t}\leq\sum_{k=s}^{t}p_k\leq U_{s,t},
    \forall\,1\leq s\leq t\leq T
    \bigg\}.
\end{aligned}
\end{equation}

For ease of presentation, define the following
linear expressions of the RHS elements:
\begin{subequations}
\label{eq:rhs_linear_expressions}
\begin{gather}
    w_t(\boldsymbol{b})=U_{t,t}-L_{t,t},\\
    r_t^{+}(\boldsymbol{b})
    =U_{t,t}+U_{t+1,t+1}-U_{t,t+1},\\
    r_t^{-}(\boldsymbol{b})
    =L_{t,t+1}-L_{t,t}-L_{t+1,t+1},
\end{gather}
\end{subequations}
where $r_0^{\pm}(\boldsymbol{b})
=r_T^{\pm}(\boldsymbol{b})=0$.

\begin{theorem}[Linear Reformulation of the Deformation-Cone Constraint]
\label{thm:deformation_cone}
The RHS vector $\boldsymbol{b}$ belongs to
$\mathcal{C}(\mathcal{X}_0)$ if and only if
the following linear constraints hold:
\begin{subequations}
\label{eq:full_rhs_deformation_constraints}
\allowdisplaybreaks[4]
\begin{gather}
    U_{s,t}+U_{s+1,t-1}
    =U_{s,t-1}+U_{s+1,t},
    \label{eq:rhs_upper_consistency}\\
    L_{s,t}+L_{s+1,t-1}
    =L_{s,t-1}+L_{s+1,t},
    \label{eq:rhs_lower_consistency}\\
    r_t^{+}(\boldsymbol{b})\geq0,\quad
    r_t^{-}(\boldsymbol{b})\geq0,
    \label{eq:rhs_coupling_nonnegative}\\
    w_t(\boldsymbol{b})
    \geq r_{t-1}^{\sigma}(\boldsymbol{b})
    +r_t^{\nu}(\boldsymbol{b}),
    \quad \sigma,\nu\in\{+,-\},
    \label{eq:rhs_compatibility}
\end{gather}
\end{subequations}
where \eqref{eq:rhs_upper_consistency} and
\eqref{eq:rhs_lower_consistency} apply to
$1\leq s\leq t-2$, $t\leq T$,
\eqref{eq:rhs_coupling_nonnegative} applies to
$t<T$, and \eqref{eq:rhs_compatibility}
applies to all $t\in\mathcal{T}$.
\end{theorem}

See Appendix~\ref{app:deformation_cone}
for the proof.

Constraints \eqref{eq:rhs_upper_consistency}
and \eqref{eq:rhs_lower_consistency} ensure
consistency among the RHS elements of overlapping
intervals. Constraints
\eqref{eq:rhs_coupling_nonnegative} and
\eqref{eq:rhs_compatibility} impose the convexity
conditions on the corresponding support function.
Thus, the implicit deformation-cone constraint
\eqref{eq:deformation_constraint} is exactly
reformulated as a set of linear equality
and inequality constraints in the original RHS
space.

\subsubsection{Compact RHS Parameterization}
\label{subsubsec:rhs_parameterization}

Although \eqref{eq:full_rhs_deformation_constraints}
provides an exact linear reformulation, it still
involves $\mathcal{O}(T^2)$ variables and constraints.
By eliminating the equality constraints through
variable substitution, we obtain the following
corollary.

\begin{corollary}[Compact Reformulation]
\label{cor:compact_deformation_cone}
The deformation-cone constraint
$\boldsymbol{b}\in\mathcal{C}(\mathcal{X}_0)$
holds if and only if there exists a unique RHS
parameter vector
\begin{equation}
\label{eq:parameter_vector}
    \boldsymbol{\theta}
    :=
    (\boldsymbol{u},\boldsymbol{l},
    \boldsymbol{r}^{+},\boldsymbol{r}^{-}),
\end{equation}
where $\boldsymbol{u},\boldsymbol{l}\in\mathbb{R}^{T}$
and $\boldsymbol{r}^{+},\boldsymbol{r}^{-}
\in\mathbb{R}^{T-1}$, such that the RHS elements
satisfy
\begin{subequations}
\label{eq:interval_bounds}
\begin{gather}
    U_{s,t}
    =\sum_{k=s}^{t}u_k
    -\sum_{k=s}^{t-1}r_k^{+},
    \label{eq:interval_upper}\\
    L_{s,t}
    =\sum_{k=s}^{t}l_k
    +\sum_{k=s}^{t-1}r_k^{-},
    \label{eq:interval_lower}
\end{gather}
\end{subequations}
and the following linear constraints hold:
\begin{subequations}
\label{eq:compatibility_constraints}
\begin{gather}
    r_t^{+}\geq0,\quad r_t^{-}\geq0,
    \quad t<T,
    \label{eq:coupling_nonnegative}\\
    u_t-l_t
    \geq r_{t-1}^{\sigma}+r_t^{\nu},
    \quad
    \sigma,\nu\in\{+,-\},
    \quad\forall t,
    \label{eq:coupling_compatibility}
\end{gather}
\end{subequations}
with $r_0^{\pm}=r_T^{\pm}=0$.
\end{corollary}

\begin{proof}
By substituting $u_t=U_{t,t}$, $l_t=L_{t,t}$,
and $r_t^{\pm}=r_t^{\pm}(\boldsymbol{b})$ into
\eqref{eq:full_rhs_deformation_constraints},
the interval consistency constraints \eqref{eq:rhs_upper_consistency}
and \eqref{eq:rhs_lower_consistency} are
equivalently eliminated through
\eqref{eq:interval_bounds}, while the remaining
inequalities reduce to
\eqref{eq:compatibility_constraints}.
\end{proof}

For subsequent developments, we define
\begin{equation}
\label{eq:geometric_parameter_cone}
    \mathcal{D}
    :=
    \{\boldsymbol{\theta}:
    \eqref{eq:compatibility_constraints}\},
\end{equation}
and denote the corresponding polytope by
\begin{equation}
\label{eq:parameterized_polytope}
    \mathcal{Q}(\boldsymbol{\theta})
    :=
    \{\boldsymbol{p}\in\mathbb{R}^{T}:
    \boldsymbol{A}\boldsymbol{p}
    \leq\boldsymbol{b}(\boldsymbol{\theta})\},
\end{equation}
where $\boldsymbol{b}(\boldsymbol{\theta})$
is constructed according to
\eqref{eq:interval_bounds}.

\begin{corollary}[Analytical Support Function]
\label{cor:analytical_support}
For any $\boldsymbol{\theta}\in\mathcal{D}$,
the support function of
$\mathcal{Q}(\boldsymbol{\theta})$ is given by
\begin{equation}
\label{eq:analytical_support}
\begin{aligned}
    h_{\mathcal{Q}}(\boldsymbol{a})
    =&\sum_{t=1}^{T}
    (u_ta_t^{+}-l_ta_t^{-})
    -\sum_{t=1}^{T-1}
    r_t^{+}\min\{a_t^{+},a_{t+1}^{+}\}\\
    &-\sum_{t=1}^{T-1}
    r_t^{-}\min\{a_t^{-},a_{t+1}^{-}\},
\end{aligned}
\end{equation}
where $a_t^{+}:=\max\{a_t,0\}$ and
$a_t^{-}:=\max\{-a_t,0\}$.
\end{corollary}

\begin{corollary}[Zonotope Representation]
\label{cor:zonotopes_family}
The deformed polytope $\mathcal{Q}(\boldsymbol{\theta})$
is a zonotope when $r_t^{+}=r_t^{-}$ for all
$t=1,\ldots,T-1$.
\end{corollary}

\subsection{Reformulation of Physical Containment Constraints}
\label{subsec:dp_containment}
To enforce the physical containment constraint
\eqref{eq:physical_containment}, we first derive
an explicit representation of the individual
flexibility set defined in
\eqref{eq:individual_flexibility} in the net power
space. We then develop an exact linear reformulation
  to ensure that each
reshaped polytope is an inner approximation of
its original flexibility set.

\subsubsection{Derivation of the Net Power Projection}
\label{subsubsec:individual_flexibility_reformulation}

To obtain an explicit representation of
$\mathcal{P}_i$ in the net power space, we first
eliminate the charging and discharging variables
$\boldsymbol{c}_i$ and $\boldsymbol{d}_i$, and then
eliminate the energy state variables
$\boldsymbol{E}_i$.
For notational simplicity, the DER index $i$
is omitted throughout this subsection.

\textit{i) Step 1: Elimination of Charging and Discharging Variables.}

We first incorporate the availability parameter
into the effective power limits:
\begin{equation}
\label{eq:effective_power_limits}
    \widehat{C}_t=\chi_t C_t,\quad
    \widehat{D}_t=\chi_t D_t.
\end{equation}

By substituting $c_t=p_t+d_t$ into
\eqref{eq:der_charging_limits} and combining it with
\eqref{eq:der_discharging_limits}, the admissible
discharging power for a given net power
$p_t\in[-\widehat{D}_t,\widehat{C}_t]$ satisfies
\begin{equation}
\label{eq:discharging_interval}
    \max\{0,-p_t\}\leq d_t
    \leq\min\{\widehat{D}_t,\widehat{C}_t-p_t\}.
\end{equation}

Let $v_t:=E_t-\alpha_tE_{t-1}$ denote the energy
increment excluding energy dissipation.
Substituting $c_t=p_t+d_t$ into
\eqref{eq:der_energy_dynamics} yields
\begin{equation}
\label{eq:energy_increment}
    v_t=a_{t0}p_t-g_td_t,
\end{equation}
where
\begin{equation}
\label{eq:energy_slopes}
    a_{t0}:=\Delta t\eta_t^{\rm c},\quad
    a_{t1}:=\frac{\Delta t}{\eta_t^{\rm d}},
    \quad g_t:=a_{t1}-a_{t0}.
\end{equation}

Since $\eta_t^{\rm c},\eta_t^{\rm d}\in(0,1]$,
we have $g_t\geq0$.
Consequently, substituting the upper and lower
bounds of $d_t$ in \eqref{eq:discharging_interval}
into \eqref{eq:energy_increment} yields the
exact feasible energy increment interval
$[v_t^{\min}(p_t),v_t^{\max}(p_t)]$, where
\begin{subequations}
\label{eq:increment_bounds}
\begin{gather}
    v_t^{\min}(p_t)
    =\max_{j_t\in\{0,1\}}
    \{a_{t,j_t}p_t-\beta_{t,j_t}\},
    \label{eq:increment_lower}\\
    v_t^{\max}(p_t)
    =\min_{j_t\in\{0,1\}}
    \{a_{t,j_t}p_t\},
    \label{eq:increment_upper}
\end{gather}
\end{subequations}
where $\beta_{t,0}=g_t\widehat{D}_t$,
$\beta_{t,1}=g_t\widehat{C}_t$, and
$j_t\in\{0,1\}$ denotes the affine branch index.

Thus, the charging and discharging variables
are exactly eliminated, and their feasibility
is equivalently characterized by
\begin{equation}
\label{eq:intermediate_projection}
    v_t^{\min}(p_t)
    \leq E_t-\alpha_tE_{t-1}
    \leq v_t^{\max}(p_t),
\end{equation}
together with the net power and energy bounds.
When $g_t=0$, the energy increment interval
reduces to a singleton, corresponding to
lossless charging and discharging.

\textit{ii) Step 2: Elimination of Energy State Variables.}

For a given net power trajectory $\boldsymbol{p}$
satisfying the net power limits, let
$[\mathcal{L}_t,\mathcal{U}_t]$ denote the
reachable energy interval at time $t$.
According to \eqref{eq:intermediate_projection},
the reachable energy interval is obtained by
intersecting the propagated energy interval
with the energy bounds at time $t$.

Starting from $\mathcal{L}_0=\mathcal{U}_0=E_0$,
the corresponding recursive expressions are
given by
\begin{subequations}
\label{eq:energy_reachability}
\begin{gather}
    \mathcal{L}_t
    =\max\{
    \underline{E}_t,\,
    \alpha_t\mathcal{L}_{t-1}+v_t^{\min}(p_t)
    \},
    \label{eq:reachable_lower}\\
    \mathcal{U}_t
    =\min\{
    \overline{E}_t,\,
    \alpha_t\mathcal{U}_{t-1}+v_t^{\max}(p_t)
    \}.
    \label{eq:reachable_upper}
\end{gather}
\end{subequations}

Provided that the preceding reachable interval
is nonempty, \eqref{eq:energy_reachability}
exactly characterizes all reachable energy states.
Consequently, the existence of a feasible energy
trajectory is equivalent to
$\mathcal{L}_t\leq\mathcal{U}_t$ for all
$t\in\mathcal{T}$.

By recursively expanding
\eqref{eq:energy_reachability}, the energy state
variables can be eliminated, yielding the
following lemma.

\begin{lemma}[Exact Net Power Projection]
\label{lem:physical_reformulation}
Define the cumulative energy retention coefficient
\begin{equation}
\label{eq:retention_coefficient}
    H_{k,t}:=\prod_{j=k+1}^{t}\alpha_j,
    \quad 0\leq k\leq t.
\end{equation}

A net power trajectory $\boldsymbol{p}$ belongs
to $\mathcal{P}$ if and only if
\begin{equation}
\label{eq:projected_power_limits}
    -\widehat{D}_t\leq p_t\leq\widehat{C}_t,
    \quad\forall t,
\end{equation}
and the following inequalities hold for all
$1\leq s\leq t\leq T$:
\begin{subequations}
\label{eq:projected_energy_constraints}
\allowdisplaybreaks[4]
\begin{gather}
    H_{s-1,t}\underline{E}_{s-1}
    +\sum_{k=s}^{t}H_{k,t}v_k^{\min}(p_k)
    \leq\overline{E}_t,
    \label{eq:projected_energy_upper}\\
    H_{s-1,t}\overline{E}_{s-1}
    +\sum_{k=s}^{t}H_{k,t}v_k^{\max}(p_k)
    \geq\underline{E}_t,
    \label{eq:projected_energy_lower}
\end{gather}
\end{subequations}
with $\underline{E}_0=\overline{E}_0=E_0$.
\end{lemma}

See Appendix~\ref{app:Individual_Flexibility}
for the proof.

\subsubsection{Exact Linear Reformulation of Physical Containment}
\label{subsubsec:dp_reformulation}

According to Lemma~\ref{lem:physical_reformulation},
for any $\boldsymbol{\theta}\in\mathcal{D}$,
the physical containment condition
$\mathcal{Q}(\boldsymbol{\theta})\subseteq\mathcal{P}$
holds if and only if the following power and
energy containment constraints are satisfied:
\begin{equation}
\label{eq:power_containment}
    u_t\leq\widehat{C}_t,\quad
    l_t\geq-\widehat{D}_t,\quad\forall t,
\end{equation}
\begin{subequations}
\label{eq:energy_containment}
\begin{gather}
    \max_{\boldsymbol{p}\in\mathcal{Q}(\boldsymbol{\theta})}
    \sum_{k=s}^{t}H_{k,t}v_k^{\min}(p_k)
    \leq\overline{E}_t-H_{s-1,t}\underline{E}_{s-1},
    \label{eq:energy_containment_upper}\\
    \min_{\boldsymbol{p}\in\mathcal{Q}(\boldsymbol{\theta})}
    \sum_{k=s}^{t}H_{k,t}v_k^{\max}(p_k)
    \geq\underline{E}_t-H_{s-1,t}\overline{E}_{s-1},
    \label{eq:energy_containment_lower}
\end{gather}
\end{subequations}
where \eqref{eq:energy_containment} applies to all
$1\leq s\leq t\leq T$.

To eliminate the optimization problems in \eqref{eq:energy_containment}, we exploit
the analytical support function of
$\mathcal{Q}(\boldsymbol{\theta})$. 
For a given interval $[s,t]$, let
$\boldsymbol{j}=(j_s,\ldots,j_t)\in\{0,1\}^{t-s+1}$
denote a branch sequence, and define the direction
vector $\boldsymbol{\omega}\in\mathbb{R}^{T}$ as
\begin{equation}
\label{eq:branch_direction}
    \omega_k=
    \begin{cases}
        H_{k,t}a_{k,j_k}, & s\leq k\leq t,\\
        0, & \text{otherwise}.
    \end{cases}
\end{equation}

Since $H_{k,t}\geq0$, by interchanging the
maximization over net power trajectories and
branch sequences, \eqref{eq:energy_containment_upper}
can be equivalently expressed as
\begin{equation}
\label{eq:upper_support_containment}
\begin{aligned}
    &\max_{\boldsymbol{j}}
    \left\{
    h_{\mathcal{Q}}(\boldsymbol{\omega})
    -\sum_{k=s}^{t}H_{k,t}\beta_{k,j_k}
    \right\}
    \leq
    \overline{E}_t-H_{s-1,t}\underline{E}_{s-1}.
\end{aligned}
\end{equation}

Similarly, by negating
\eqref{eq:energy_containment_lower}, we obtain
\begin{equation}
\label{eq:lower_support_containment}
    \max_{\boldsymbol{j}}
    h_{\mathcal{Q}}(-\boldsymbol{\omega})
    \leq
    H_{s-1,t}\overline{E}_{s-1}-\underline{E}_t.
\end{equation}

Since $\boldsymbol{\omega}\geq\boldsymbol{0}$,
substituting \eqref{eq:branch_direction} into
the analytical support function
\eqref{eq:analytical_support} yields
\begin{subequations}
\allowdisplaybreaks[4]
\label{eq:branch_support}
\begin{gather}
\begin{aligned}
    h_{\mathcal{Q}}(\boldsymbol{\omega})
    =&\sum_{k=s}^{t}H_{k,t}a_{k,j_k}u_k\\
    &-\sum_{k=s}^{t-1}H_{k+1,t}r_k^{+}
    \min\{\alpha_{k+1}a_{k,j_k},
    a_{k+1,j_{k+1}}\},
\end{aligned}\\
\begin{aligned}
    h_{\mathcal{Q}}(-\boldsymbol{\omega})
    =&-\sum_{k=s}^{t}H_{k,t}a_{k,j_k}l_k\\
    &-\sum_{k=s}^{t-1}H_{k+1,t}r_k^{-}
    \min\{\alpha_{k+1}a_{k,j_k},
    a_{k+1,j_{k+1}}\},
\end{aligned}
\end{gather}
\end{subequations}
where $H_{k,t}=\alpha_{k+1}H_{k+1,t}$
follows directly from \eqref{eq:retention_coefficient}.

Accordingly, the energy containment constraints
\eqref{eq:energy_containment} are equivalent to
\begin{subequations}
\label{eq:branch_containment}
\begin{gather}
    \max_{\boldsymbol{j}}
    F_{s,t}^{+}(\boldsymbol{j})
    \leq\overline{E}_t,\\
    \max_{\boldsymbol{j}}
    F_{s,t}^{-}(\boldsymbol{j})
    \leq-\underline{E}_t,
\end{gather}
\end{subequations}
where
\begin{subequations}
\label{eq:branch_expressions}
\allowdisplaybreaks[4]
\begin{gather}
\begin{aligned}
    F_{s,t}^{+}(\boldsymbol{j})
    =&H_{s-1,t}\underline{E}_{s-1}
    +h_{\mathcal{Q}}(\boldsymbol{\omega})
    -\sum_{k=s}^{t}H_{k,t}\beta_{k,j_k},
\end{aligned}
\label{eq:upper_branch_expression}\\
    F_{s,t}^{-}(\boldsymbol{j})
    =-H_{s-1,t}\overline{E}_{s-1}
    +h_{\mathcal{Q}}(-\boldsymbol{\omega}).
\label{eq:lower_branch_expression}
\end{gather}
\end{subequations}

Although the optimization over $\boldsymbol{p}$
has been analytically eliminated, maximizing
$F_{s,t}^{\pm}(\boldsymbol{j})$ still involves
an exponential number of branch sequences.
However, owing to the temporal chain structure
of \eqref{eq:branch_support},
$F_{s,t}^{\pm}(\boldsymbol{j})$ admits a
recursive representation.
For notational convenience, define
\begin{subequations}
\label{eq:dp_coefficients}
\begin{gather}
    n_{t,j}^{+}:=a_{t,j}u_t-\beta_{t,j},\\
    n_{t,j}^{-}:=-a_{t,j}l_t,\\
    B_{t-1}^{+}:=\underline{E}_{t-1},\quad
    B_{t-1}^{-}:=-\overline{E}_{t-1},
\end{gather}
\end{subequations}
and
\begin{equation}
\label{eq:dp_transition_coefficient}
    \gamma_{t,k,j}
    :=\min\{\alpha_ta_{t-1,k},a_{t,j}\},
    \quad t\geq2,
\end{equation}
where $j,k\in\{0,1\}$.

According to \eqref{eq:branch_support} and
\eqref{eq:branch_expressions}, for $s<t$,
we have
\begin{equation}
\label{eq:branch_recursion}
\begin{aligned}
    F_{s,t}^{\sigma}(\boldsymbol{j})
    =&\alpha_t
    F_{s,t-1}^{\sigma}(\boldsymbol{j}_{-})
    +n_{t,j_t}^{\sigma}
    -r_{t-1}^{\sigma}
    \gamma_{t,j_{t-1},j_t},
\end{aligned}
\end{equation}
where $\sigma\in\{+,-\}$ and
$\boldsymbol{j}_{-}=(j_s,\ldots,j_{t-1})$.
For $s=t$, we have
\begin{equation}
\label{eq:branch_initialization}
    F_{t,t}^{\sigma}(j)
    =\alpha_tB_{t-1}^{\sigma}+n_{t,j}^{\sigma}.
\end{equation}

To avoid enumerating all intervals and branch
sequences, define
\begin{equation}
\label{eq:dp_state}
    Z_{t,j}^{\sigma}
    :=\max_{\substack{1\leq s\leq t\\
    \boldsymbol{j}:j_t=j}}
    F_{s,t}^{\sigma}(\boldsymbol{j}).
\end{equation}
That is, $Z_{t,j}^{\sigma}$ represents the
worst-case value over all intervals ending
at period $t$ with terminal branch $j$.

Since $\alpha_t\geq0$,
\eqref{eq:branch_recursion} and
\eqref{eq:branch_initialization} yield
\begin{equation}
\label{eq:dp_initialization}
    Z_{1,j}^{\sigma}
    =\alpha_1B_0^{\sigma}+n_{1,j}^{\sigma},
\end{equation}
and, for $t\geq2$,
\begin{equation}
\label{eq:dp_recursion}
\begin{aligned}
    Z_{t,j}^{\sigma}
    =\max\bigg\{
    &\alpha_tB_{t-1}^{\sigma}
    +n_{t,j}^{\sigma},
    \max_{k\in\{0,1\}}
    \big\{
    \alpha_tZ_{t-1,k}^{\sigma}
    +n_{t,j}^{\sigma}\\
    &\qquad-r_{t-1}^{\sigma}\gamma_{t,k,j}
    \big\}
    \bigg\}.
\end{aligned}
\end{equation}

The first term represents a new interval
starting at period $t$, whereas the second
extends an existing interval from period $t-1$.
Consequently, only two states per period are
required for each energy containment condition.

Accordingly, \eqref{eq:branch_containment}
is equivalent to
\begin{equation}
\label{eq:exact_dp_bounds}
    Z_{t,j}^{+}\leq\overline{E}_t,\quad
    Z_{t,j}^{-}\leq-\underline{E}_t,
    \quad\forall t,j.
\end{equation}

By introducing continuous auxiliary variables
$z_{t,j}^{\sigma}\in\mathbb{R}$, the physical
containment constraint is exactly characterized
by \eqref{eq:power_containment} and the following
linear constraints:
\begin{subequations}
\label{eq:linear_dp_containment}
\begin{align}
    &z_{t,j}^{\sigma}
    \geq\alpha_tB_{t-1}^{\sigma}
    +n_{t,j}^{\sigma},
    \label{eq:dp_start}\\
    &z_{t,j}^{\sigma}
    \geq\alpha_tz_{t-1,k}^{\sigma}
    +n_{t,j}^{\sigma}
    -r_{t-1}^{\sigma}\gamma_{t,k,j},
    \label{eq:dp_transition}\\
    &z_{t,j}^{+}\leq\overline{E}_t,
    \label{eq:dp_upper}\\
    &z_{t,j}^{-}\leq-\underline{E}_t,
    \label{eq:dp_lower}
\end{align}
\end{subequations}
for all $t\in\mathcal{T}$, $j,k\in\{0,1\}$,
and $\sigma\in\{+,-\}$, where
\eqref{eq:dp_transition} applies to $t\geq2$.

By restoring the DER index $i$, we denote
the feasible parameter region satisfying both
the deformation and physical containment
constraints as
\begin{equation}
\label{eq:dp_feasible_set}
\begin{aligned}
    \mathcal{F}_i^{\rm DP}
    :=\big\{
    (\boldsymbol{\theta}_i,\boldsymbol{z}_i):
    &\ \boldsymbol{\theta}_i\in\mathcal{D},
     \eqref{eq:power_containment},
    \eqref{eq:linear_dp_containment}
    \big\}.
\end{aligned}
\end{equation}

\subsection{Reformulation of the Objective Function}
\label{subsec:maximum_volume}

By exploiting the structure of the deformed polytope,
we first derive a recursive expression for its volume
and then reformulate the volume maximization problem
as an equivalent SOCP.

 \subsubsection{Recursive Volume Characterization of Deformed Polytopes}
\label{subsubsec:analytical_volume}

Due to the translation invariance of volume, let
$y_t=p_t-l_t$ and $w_t=u_t-l_t$.
The volume of $\mathcal{Q}(\boldsymbol{\theta})$
depends only on the widths $w_t$ and coupling
parameters $r_t^{\pm}$.

\textit{2-D Case:}
For $T=2$, according to \eqref{eq:interval_bounds},
the deformed polytope can be expressed as
\begin{equation}
\label{eq:volume_2d_polytope}
\begin{gathered}
    0\leq y_1\leq w_1,\quad
    0\leq y_2\leq w_2,\\
    r_1^{-}\leq y_1+y_2
    \leq w_1+w_2-r_1^{+}.
\end{gathered}
\end{equation}
Geometrically, this polytope is obtained by
removing two triangular regions from the
rectangle $[0,w_1]\times[0,w_2]$.
Its area is therefore given by
\begin{equation}
\label{eq:volume_2d}
    \operatorname{Vol}_2(\mathcal{Q})
    =w_1w_2-\kappa_1,
\end{equation}
where
\begin{equation}
\label{eq:volume_coefficient}
    \kappa_t:=
    \frac{(r_t^{+})^2+(r_t^{-})^2}{2},
    \quad t<T.
\end{equation}

\textit{3-D Case:}
For $T=3$, we calculate the volume by integrating
the two-dimensional cross-sectional areas.
Specifically, fixing $y_1=x\in[0,w_1]$ and
combining the interval constraints yields
\begin{subequations}
\label{eq:volume_3d_slice}
\begin{gather}
    \phi_1^{-}(x)\leq y_2
    \leq w_2-\phi_1^{+}(x),\\
    0\leq y_3\leq w_3,\\
    r_2^{-}+\phi_1^{-}(x)
    \leq y_2+y_3
    \leq w_2+w_3-r_2^{+}-\phi_1^{+}(x),
\end{gather}
\end{subequations}
where
\begin{subequations}
\label{eq:slice_reduction}
\begin{gather}
    \phi_t^{-}(x):=[r_t^{-}-x]_{+},\\
    \phi_t^{+}(x):=[r_t^{+}-w_t+x]_{+},
\end{gather}
\end{subequations}
and $[x]_{+}:=\max\{x,0\}$.

By introducing the variable substitution
\begin{equation}
    y_2'=y_2-\phi_1^{-}(x),
\end{equation}
and defining the modified width
\begin{equation}
\label{eq:slice_width}
    w_2'(x):=w_2-\phi_1(x),
\end{equation}
where $\phi_t(x):=\phi_t^{-}(x)+\phi_t^{+}(x)$,
\eqref{eq:volume_3d_slice} becomes
\begin{equation}
\label{eq:translated_3d_slice}
\begin{gathered}
    0\leq y_2'\leq w_2'(x),\quad
    0\leq y_3\leq w_3,\\
    r_2^{-}\leq y_2'+y_3
    \leq w_2'(x)+w_3-r_2^{+}.
\end{gathered}
\end{equation}

Notably, the resulting cross-section retains
the same structure as the two-dimensional
polytope in \eqref{eq:volume_2d_polytope},
with only its first width modified.

Let $M_t=\max\{r_t^{+},r_t^{-}\}$.
According to \eqref{eq:compatibility_constraints},
$w_1\geq M_1$ and $w_2\geq M_1+M_2$.
Since $0\leq\phi_1(x)\leq M_1$,
we have $w_2'(x)\geq M_2$, preserving the
compatibility conditions of the cross-section.
Therefore, according to \eqref{eq:volume_2d},
its area is given by
\begin{equation}
\label{eq:cross_section_area}
\begin{aligned}
    A(x)
    =w_2'(x)w_3-\kappa_2
    =[w_2-\phi_1(x)]w_3-\kappa_2.
\end{aligned}
\end{equation}

Since
\begin{equation}
\label{eq:slice_integral}
    \int_0^{w_1}\phi_1(x)\,\mathrm{d}x
    =\kappa_1,
\end{equation}
the three-dimensional volume is obtained as
\begin{equation}
\label{eq:volume_3d}
\begin{aligned}
    \operatorname{Vol}_3(\mathcal{Q})
    =\int_0^{w_1}A(x)\,\mathrm{d}x
    =w_1(w_2w_3-\kappa_2)-\kappa_1w_3.
\end{aligned}
\end{equation}

The above variable substitution  motivates the following recursive
volume formula.
 
\begin{theorem}[Recursive Volume Formula]
\label{thm:analytical_volume}
For any $\boldsymbol{\theta}\in\mathcal{D}$,
the volume of $\mathcal{Q}(\boldsymbol{\theta})$
is given by
\begin{equation}
\label{eq:analytical_volume}
    \operatorname{Vol}_T
    (\mathcal{Q}(\boldsymbol{\theta}))=V_T,
\end{equation}
where $V_t$ denotes the volume of the polytope
constructed over the first $t$ periods and satisfies
\begin{subequations}
\label{eq:volume_recursion}
\begin{gather}
    V_0=1,\quad V_1=w_1,\\
    V_t=w_tV_{t-1}-\kappa_{t-1}V_{t-2},
    \quad t=2,\ldots,T.
\end{gather}
\end{subequations}
\end{theorem}

\begin{proof}
The result holds for $t=1$ and $t=2$.
Suppose it holds for all lower-dimensional cases.
Fixing $y_t=x\in[0,w_t]$ yields a
$(t-1)$-dimensional polytope of the same family,
with its last width reduced by
\begin{equation}
    \psi_{t-1}(x)
    =[r_{t-1}^{-}-x]_+
    +[r_{t-1}^{+}-w_t+x]_+.
\end{equation}
Since $\psi_{t-1}(x)\leq M_{t-1}$,
the compatibility conditions remain satisfied.
By the induction hypothesis, the cross-sectional
volume is $V_{t-1}-\psi_{t-1}(x)V_{t-2}.$
Integrating over $x\in[0,w_t]$ gives
$V_t=w_tV_{t-1}-\kappa_{t-1}V_{t-2},$
where
$\int_0^{w_t}\psi_{t-1}(x)\mathrm{d}x
=\kappa_{t-1}$.
This completes the proof.
\end{proof}



Notably, \eqref{eq:volume_recursion} coincides
with the determinant recursion of a symmetric
tridiagonal matrix \cite{golub2013matrix}.
Consequently,
\begin{equation}
\label{eq:volume_determinant}
    \operatorname{Vol}_T
    (\mathcal{Q}(\boldsymbol{\theta}))
    =\det(\boldsymbol{K}),
\end{equation}
where
\begin{equation}
\label{eq:volume_matrix}
\boldsymbol{K}=
\begin{bmatrix}
w_1 & -\sqrt{\kappa_1} & & \\
-\sqrt{\kappa_1} & w_2 & \ddots & \\
& \ddots & \ddots & -\sqrt{\kappa_{T-1}}\\
& & -\sqrt{\kappa_{T-1}} & w_T
\end{bmatrix}.
\end{equation}
According to \eqref{eq:compatibility_constraints},
\begin{equation}
    w_t\geq M_{t-1}+M_t
    \geq\sqrt{\kappa_{t-1}}+\sqrt{\kappa_t},
\end{equation}
where $M_0=M_T=\kappa_0=\kappa_T=0$.
Thus, $\boldsymbol{K}$ is symmetric diagonally
dominant with nonnegative diagonal entries,
implying $\boldsymbol{K}\succeq0$.

\subsubsection{Exact SOCP Reformulation of Volume Formula}
\label{subsubsec:maximum_volume_socp}

According to Property~\ref{prop:rhs_additivity},
the aggregate flexibility set is given by
\begin{equation}
\label{eq:aggregate_deformed_polytope}
    \mathcal{Q}^{\rm agg}
    =\mathcal{Q}(\boldsymbol{\theta}^{\rm agg}),
    \quad
    \boldsymbol{\theta}^{\rm agg}
    =\sum_{i=1}^{N}\boldsymbol{\theta}_i.
\end{equation}

According to \eqref{eq:volume_determinant},
maximizing the aggregate volume is equivalent
to maximizing $\det(\boldsymbol{K}^{\rm agg})^{1/T}$,
where $\boldsymbol{K}^{\rm agg}$ is constructed
from $\boldsymbol{\theta}^{\rm agg}$ according to
\eqref{eq:volume_matrix}.

Since $\mathcal{D}$ is a convex cone,
$\boldsymbol{\theta}^{\rm agg}\in\mathcal{D}$,
which implies $\boldsymbol{K}^{\rm agg}\succeq0$.
Provided that a full-dimensional aggregate inner
approximation exists, the maximum aggregate volume
is strictly positive, and hence the optimal
$\boldsymbol{K}^{\rm agg}$ is positive definite. 
For $\boldsymbol{K}^{\rm agg}\succ0$, its standard
$\boldsymbol{L}\boldsymbol{D}\boldsymbol{L}^{\top}$
factorization \cite{golub2013matrix} yields
\begin{subequations}
\label{eq:ldl_recursion}
\allowdisplaybreaks[4]
\begin{gather}
    \zeta_1=w_1^{\rm agg},\\
    \zeta_{t+1}
    =w_{t+1}^{\rm agg}
    -\frac{\kappa_t^{\rm agg}}{\zeta_t},
    \quad t<T,\\
    \det(\boldsymbol{K}^{\rm agg})
    =\prod_{t=1}^{T}\zeta_t,
\end{gather}
\end{subequations}
where $\zeta_t$ denotes the $t$th diagonal element
of $\boldsymbol{D}$. 

By introducing nonnegative auxiliary variables
$s_t$, the $T$th root of the determinant can be
equivalently expressed as
\begin{equation}
\label{eq:volume_conic_equivalence}
    \det(\boldsymbol{K}^{\rm agg})^{1/T}
    =
    \max_{\boldsymbol{s},\boldsymbol{\delta}}
    \left(\prod_{t=1}^{T}s_t\right)^{1/T},
\end{equation}
subject to
\begin{subequations}
\label{eq:volume_socp}
\allowdisplaybreaks[4]
\begin{gather}
    0\leq s_1\leq w_1^{\rm agg},\quad
    s_t\geq0,\quad\forall t,\\
    \delta_{t+1}
    =w_{t+1}^{\rm agg}-s_{t+1}\geq0,
    \quad t<T,\\
    (r_t^{+,\rm agg})^2
    +(r_t^{-,\rm agg})^2
    \leq2s_t\delta_{t+1},
    \quad t<T.
\end{gather}
\end{subequations}
where
\begin{subequations}
\label{eq:aggregate_parameters}
\begin{gather}
    w_t^{\rm agg}
    :=\sum_{i=1}^{N}(u_{i,t}-l_{i,t}),
    \quad\forall t,
    \label{eq:joint_socp_width}\\
    r_t^{\pm,\rm agg}
    :=\sum_{i=1}^{N}r_{i,t}^{\pm},
    \quad t<T.
    \label{eq:joint_socp_coupling}
\end{gather}
\end{subequations}

For any feasible $\boldsymbol{s}$ with strictly
positive entries, \eqref{eq:volume_socp} implies
\begin{equation}
    s_{t+1}\leq w_{t+1}^{\rm agg}
    -\frac{\kappa_t^{\rm agg}}{s_t}.
\end{equation}
Since $s_1\leq\zeta_1$, induction yields
$s_t\leq\zeta_t$ for all $t$, with equality
attainable by setting $s_t=\zeta_t$.

Combining the reformulated deformation-cone
constraint \eqref{eq:compatibility_constraints},
physical containment constraints
\eqref{eq:power_containment} and
\eqref{eq:linear_dp_containment},
and volume maximization reformulation
\eqref{eq:volume_conic_equivalence}--\eqref{eq:volume_socp},
the original aggregation problem
\eqref{eq:joint_aggregation_problem}
can be exactly reformulated as the following SOCP:
\begin{subequations}
\label{eq:joint_socp}
\allowdisplaybreaks[4]
\begin{align}
    \max_{\substack{
    \{\boldsymbol{\theta}_i,\boldsymbol{z}_i\}_{i=1}^{N}
    \tau,\boldsymbol{s},\boldsymbol{\delta}
    }}
    \quad&\tau
    \label{eq:joint_socp_objective}\\
    \text{s.t.}\quad&
    \eqref{eq:compatibility_constraints},
   \eqref{eq:power_containment},
    \eqref{eq:linear_dp_containment},
    \quad\forall i,
    \label{eq:joint_socp_containment}\\
    &\eqref{eq:volume_socp},
    \label{eq:joint_socp_volume}\\
    &0\leq\tau\leq
    \left(\prod_{t=1}^{T}s_t\right)^{1/T}.
    \label{eq:joint_socp_geometric_mean}
\end{align}
\end{subequations}
All constraints in \eqref{eq:joint_socp} are linear
or second-order cone representable, including
the geometric mean constraint
\eqref{eq:joint_socp_geometric_mean}
\cite{bental2001lectures}.
Therefore, \eqref{eq:joint_socp} is an SOCP,
whose optimal objective value $\tau^*$ yields
the maximum aggregate volume:
\begin{equation}
\label{eq:optimal_aggregate_volume}
    \operatorname{Vol}_T(\mathcal{Q}^{\rm agg,*})
    =(\tau^*)^T.
\end{equation}

\section{Case Studies}
\label{sec:experiments}

\subsection{Experimental Settings}
\label{subsec:experimental_settings}

To evaluate the effectiveness of the proposed method,
we compare it with three representative state-of-the-art (SoTA)
inner-approximation aggregation methods, covering both
fixed and adjustable geometric templates:
zonotope-based \cite{muller2019aggregation},
affine transformation-based \cite{altaha2025efficient},
and MILP-based projection \cite{wang2021aggregate}.
The proposed deformed polytope-based method is
denoted as DP.
We consider the aggregation of DERs with heterogeneous
availability windows and operational parameters.
The individual DER parameters are generated according
to Table~\ref{tab:ev_parameters}.

To quantify the inner-approximation accuracy of
high-dimensional polytopes, we randomly sample
$M=2000$ directions and calculate the average
ratio of the directional widths of the approximate
and exact aggregate flexibility sets:
\begin{equation}
\label{eq:aggregation_accuracy}
    \mathrm{Acc}
    =\frac{1}{M}\sum_{m=1}^{M}
    \frac{
    h_{\mathcal{Q}^{\rm agg}}(\boldsymbol{a}_m)
    +h_{\mathcal{Q}^{\rm agg}}(-\boldsymbol{a}_m)
    }{
    h_{\mathcal{P}^{\rm agg}}(\boldsymbol{a}_m)
    +h_{\mathcal{P}^{\rm agg}}(-\boldsymbol{a}_m)
    }\times100\%,
\end{equation}
where $\boldsymbol{a}_m\in\mathbb{R}^{T}$ denotes
the $m$th sampled direction.

Note that the affine transformation-based method
does not directly provide an H-representation in
the net power space, but instead performs aggregation
in the joint charging and discharging power space.
Therefore, auxiliary net power variables are introduced
to evaluate the aggregation accuracy according to
\eqref{eq:aggregation_accuracy}.
The zonotope-based method is implemented according
to Corollary~\ref{cor:zonotopes_family}.

\begin{table}[!htbp]
\centering
\caption{Parameter Settings of Individual DERs}
\label{tab:ev_parameters}
\renewcommand{\arraystretch}{1.0}
\begin{tabular}{lc}
\toprule
\textbf{Parameter} & \textbf{Distribution/Range} \\
\midrule
$\overline{E}_{i,t}$
& $\mathcal{U}(30,100)$ kWh \\
$\underline{E}_{i,t}$
& $0$ kWh \\
$C_{i,t}=D_{i,t}$
& $\mathcal{U}(3,100)$ kW \\
$\eta_{i,t}^{\rm c}=\eta_{i,t}^{\rm d}$
& $\mathcal{U}(0.85,0.95)$ \\
$\alpha_{i,t}$
& $\mathcal{U}(0.95,1)$ \\
$E_{i,0}$
& $\overline{E}_{i,t}\times\mathcal{N}(0.5,0.1^2)$ \\
Required energy
& $\overline{E}_{i,t}\times\mathcal{U}(0.6,0.9)$ \\
Availability duration
& $\{4,5,\ldots,24\}$ h \\
\bottomrule
\end{tabular}
\end{table}

All experiments are conducted on a desktop computer
equipped with an Intel Core i5-14600KF processor and
32 GB of RAM. All optimization models are implemented
in Python 3.13.5 and solved using Gurobi 12.0.3.

\subsection{Two-Dimensional Illustrative Example}
\label{subsec:2d_example}

\begin{figure}[!htbp]
    \centering
    \includegraphics[
        width=\linewidth,
    ]{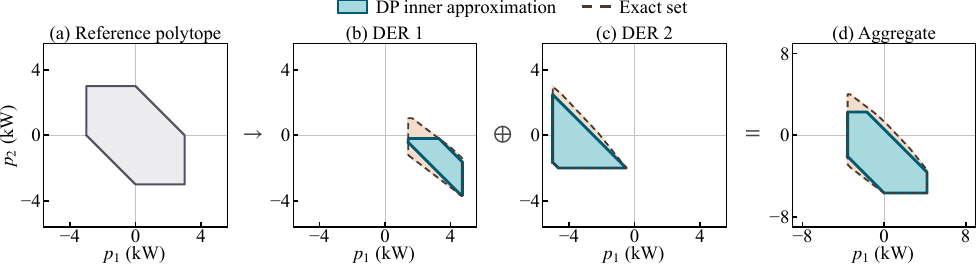}
    \caption{Illustration of flexibility aggregation
    via deformed polytopes.}
    \label{fig:dp_geometry}
\end{figure}

We first illustrate the proposed aggregation method
using a two-dimensional example with two time periods.
As shown in Fig.~\ref{fig:dp_geometry}(a), the selected
reference polytope is a centrally symmetric hexagon.
By solving \eqref{eq:joint_socp}, the individual
flexibility sets are reshaped into deformed
polytopes, whose Minkowski sum yields an inner
approximation of the exact aggregate flexibility set.

\begin{figure}[!htbp]
    \centering
    \includegraphics[width=0.6\linewidth]{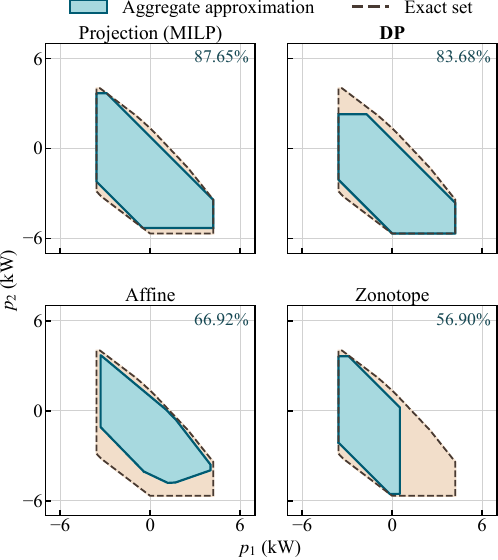}
    \caption{Comparison of aggregate flexibility sets
    obtained by different inner-approximation methods
    in the two-dimensional example. (For the affine
    transformation-based method, the net power projection
    is obtained through variable elimination.)}
    \label{fig:aggregate_domains}
\end{figure}

Fig.~\ref{fig:aggregate_domains} further compares
the aggregate flexibility sets obtained by different
inner-approximation methods. Among all methods,
DP achieves the second-highest aggregation accuracy, surpassed only by the MILP-based projection
method. However, the latter requires
repeatedly solving MILPs, severely limiting its
applicability to large-scale multi-period DER aggregation.
Moreover, the aggregation accuracy generally decreases
as the geometric freedom of the inner approximations
becomes more restricted, with the zonotope-based method
capturing only 56.90\% of the area of the exact
aggregate flexibility set.

\subsection{Large-Scale Aggregation Comparison}
\label{subsec:large_scale_aggregation}

\subsubsection{Scalability with DER Population Size}
\label{subsubsec:fleet_scaling}

To evaluate the effectiveness and scalability of the
proposed method, we consider five aggregation scales
ranging from 50 to 3000 DERs over 24 time periods
with a time resolution of 60 min. Due to its limited
scalability, the MILP-based projection method is
excluded from the subsequent comparisons.
DP consistently maintains an aggregation accuracy
above 85\% across all population sizes, substantially
outperforming the other two methods.
In terms of computational efficiency, DP achieves
aggregation times comparable to those of the
Zonotope method, whereas the Affine method requires considerably
longer computation times due to the large-scale
optimization problems involved in individual
inner approximations.
These results demonstrate that DP achieves higher
aggregation accuracy without substantially sacrificing
computational efficiency, making it particularly
suitable for large-scale DER aggregation.

\begin{figure}[!htbp]
    \centering
    \includegraphics[width=\linewidth]{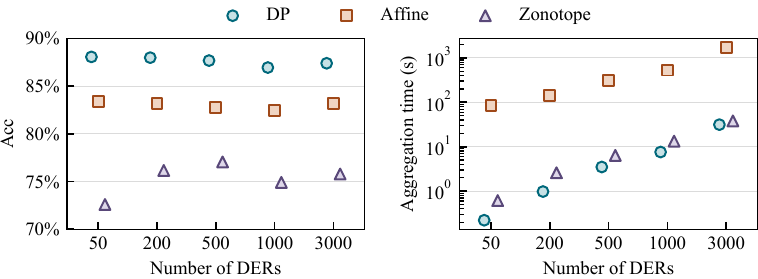}
    \caption{Comparison of aggregation accuracy and
    computation time under different DER population sizes.}
    \label{fig:fleet_scaling}
\end{figure}

\subsubsection{Sensitivity to Time Horizon and Resolution}
\label{subsubsec:temporal_scaling}

\begin{figure}[!htbp]
    \centering
    \includegraphics[width=\linewidth]{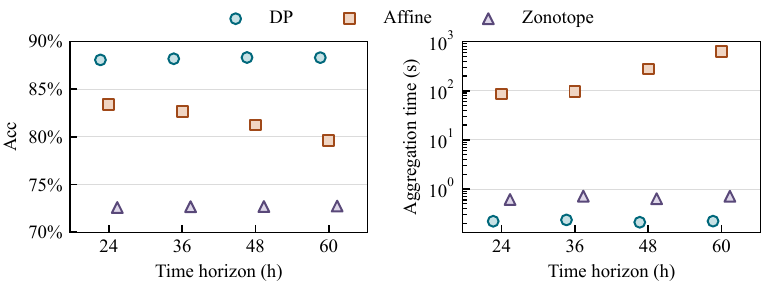}
    \caption{Comparison of aggregation accuracy and
    computation time under different time horizons.}
    \label{fig:horizon_scaling}
\end{figure}

\begin{figure}[!htbp]
    \centering
    \includegraphics[width=\linewidth]{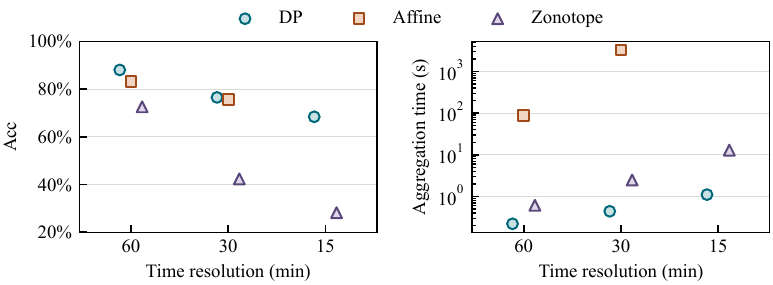}
    \caption{Comparison of aggregation accuracy and
    computation time under different time resolutions.}
    \label{fig:resolution_scaling}
\end{figure}

Furthermore, we fix the DER population size at 50 and
investigate the aggregation accuracy and computational
efficiency of the three methods under different time horizons
(with a fixed time resolution of 1 h) and time resolutions
(with a fixed time horizon of 24 h), as illustrated in
Figs.~\ref{fig:horizon_scaling} and \ref{fig:resolution_scaling},
respectively. The results of Affine at the 15-min resolution
are omitted because its computation time exceeds 5 h.

As the time horizon increases from 24 to 60 h, DP maintains
a stable aggregation accuracy of approximately 88\%,
whereas the accuracy of Affine gradually decreases.
Meanwhile, the computation time of DP remains nearly
constant, in contrast to the substantial increase observed
for Affine.
As the time resolution becomes finer, the aggregation
accuracy  decreases due to the increased
dimensionality of the flexibility sets. Nevertheless, DP
consistently achieves the highest accuracy among the
compared methods. Even at the 15-min resolution, DP
retains an aggregation accuracy of approximately 68\%
with a computation time of around 1 s, whereas the
accuracy of Zonotope drops below 30\%.
These results demonstrate the superior scalability of DP
in high-dimensional flexibility aggregation.

\subsubsection{Benefits of Joint Volume Maximization}
\label{subsubsec:joint_volume_comparison}

\begin{figure}[!htbp]
    \centering
    \includegraphics[width=\linewidth]{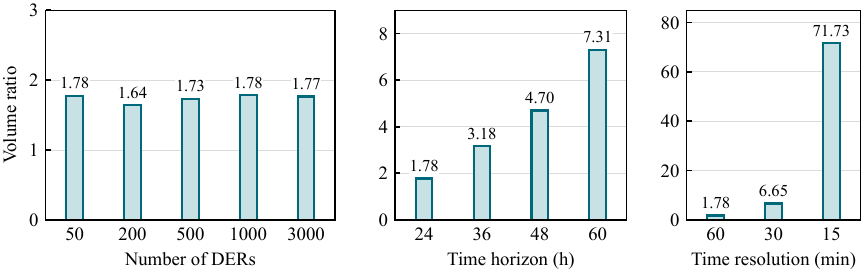}
    \caption{Aggregate volume ratios of DP to DP-individual
    under different population sizes, time horizons,
    and time resolutions.}
    \label{fig:volume_comparison}
\end{figure}

To evaluate the benefit of directly maximizing the
aggregate volume, we compare DP with DP-individual,
which independently maximizes the volume of each DER's
inner approximation before aggregation, under the
aforementioned experimental settings.
As shown in Fig.~\ref{fig:volume_comparison}, the advantage
of joint volume maximization becomes particularly pronounced
in high-dimensional settings. At a time resolution of 15 min,
corresponding to a 96-dimensional flexibility space, DP
achieves an aggregate volume 71.73 times that of
DP-individual. These results demonstrate that independently
maximizing individual flexibility volumes can lead to
substantial aggregate flexibility losses, highlighting the
importance of directly maximizing the aggregate volume.

\section{Conclusions}
\label{sec:conclusion}
This paper proposes a deformed polytope-based method
for flexibility aggregation of  DERs.
By reshaping individual flexibility sets within a
common deformation family, their Minkowski sum
can be computed exactly through RHS summation.
The deformation-cone and physical containment
constraints are exactly reformulated as compact
linear constraints, while the analytical volume
formula enables direct maximization of the aggregate
volume through SOCP.
Numerical results demonstrate that the proposed
method achieves a superior trade-off between
approximation accuracy and computational efficiency
compared with existing aggregation methods.
Furthermore, jointly maximizing the aggregate volume
rather than independently maximizing individual
volumes effectively reduces flexibility loss.

\appendices

\numberwithin{equation}{section}
\renewcommand{\theequation}{\Alph{section}\arabic{equation}}

\section{Proof of Theorem~\ref{thm:deformation_cone}}
\label{app:deformation_cone}

\begin{proof}
Under the linear embedding \cite{axler2024linear}
\begin{equation}
\label{eq:graph_embedding}
    \boldsymbol{p}\mapsto
    \left(-\sum_{t=1}^{T}p_t,p_1,\ldots,p_T\right),
\end{equation}
the reference polytope corresponds, up to
translation and scaling, to the graphical
zonotope of the graph $G=(V,E)$, where
\begin{gather}
    V=\{0,1,\ldots,T\},\\
    E=\{\{0,t\}:t\in\mathcal{T}\}
    \cup\{\{t,t+1\}:t<T\}.
\end{gather}

According to Theorem 2.6 in
\cite{padrol2025deformed}, define the submodular
difference as
\begin{equation}
\label{eq:graph_submodular_difference}
\begin{aligned}
    \Delta_{t_1,t_2}(S)
    :=&h(S\cup\{t_1\})+h(S\cup\{t_2\})\\
    &-h(S)-h(S\cup\{t_1,t_2\}).
\end{aligned}
\end{equation}
The deformation-cone constraint is characterized by
\begin{equation}
\label{eq:graph_submodularity}
    \Delta_{t_1,t_2}(S)
    \begin{cases}
        =0, & \{t_1,t_2\}\notin E,\\
        \geq0, & \{t_1,t_2\}\in E,
    \end{cases}
\end{equation}
where $t_1,t_2\in V$ are distinct vertices.
For $\{t_1,t_2\}\notin E$, the equality holds
for all $S\subseteq V\setminus\{t_1,t_2\}$.
For $\{t_1,t_2\}\in E$, it suffices to consider
$S\subseteq N(t_1)\cap N(t_2)$, where $N(t)$
denotes the neighbor set of vertex $t$.

By applying the equality condition in
\eqref{eq:graph_submodularity} to nonadjacent
temporal vertices and successively adding vertices
in chronological order, the support values for
any $S\subseteq\mathcal{T}$ can be expressed as
\begin{subequations}
\label{eq:graph_support_parameters}
\begin{gather}
    h(S)=
    \sum_{k\in S}u_k
    -\sum_{\{k,k+1\}\subseteq S}r_k^{+},\\
    h(V\setminus S)=
    -\sum_{k\in S}l_k
    -\sum_{\{k,k+1\}\subseteq S}r_k^{-},
\end{gather}
\end{subequations}
where $u_k=U_{k,k}$, $l_k=L_{k,k}$, and
$r_k^{\pm}=r_k^{\pm}(\boldsymbol{b})$.

Depending on the connectivity between $t_1$
and $t_2$, three cases are considered. 

\textit{Case 1: $\{t_1,t_2\}\notin E$.}
Without loss of generality, let $t_1=s$ and
$t_2=t$, with $t\geq s+2$.
By setting $S=[s+1,t-1]$ and
$S=V\setminus[s,t]$, respectively, we obtain
\begin{subequations}
\allowdisplaybreaks[4]
\begin{gather}
    \Delta_{s,t}([s+1,t-1])
    =U_{s,t-1}+U_{s+1,t}
    -U_{s+1,t-1}-U_{s,t},\\
    \Delta_{s,t}(V\setminus[s,t])
    =L_{s,t}+L_{s+1,t-1}
    -L_{s,t-1}-L_{s+1,t}.
\end{gather}
\end{subequations}
Setting both expressions to zero yields
\eqref{eq:rhs_upper_consistency} and
\eqref{eq:rhs_lower_consistency}.


\textit{Case 2: $\{t_1,t_2\}\in E$ with
$t_1,t_2\in\mathcal{T}$.}
Without loss of generality, let $t_1=t$ and
$t_2=t+1$. Since
$N(t)\cap N(t+1)=\{0\}$,
substituting \eqref{eq:graph_support_parameters}
into \eqref{eq:graph_submodularity} yields
\begin{subequations}
\begin{gather}
    \Delta_{t,t+1}(\varnothing)=r_t^{+},\\
    \Delta_{t,t+1}(\{0\})=r_t^{-},
\end{gather}
\end{subequations}
where $\Delta_{t_1,t_2}(S)$ denotes the left-hand
side of \eqref{eq:graph_submodularity}.
The nonnegativity of these expressions directly
establishes \eqref{eq:rhs_coupling_nonnegative}.

\textit{Case 3: $\{t_1,t_2\}\in E$ with
$t_1=0$ or $t_2=0$.}
Without loss of generality, let $t_1=0$ and
$t_2=t$. Define the common-neighbor set as
\begin{equation}
    J_t:=N(0)\cap N(t)
    =\{t-1,t+1\}\cap\mathcal{T}.
\end{equation}

Substituting \eqref{eq:graph_support_parameters}
into \eqref{eq:graph_submodularity} gives
\begin{equation}
\begin{aligned}
    \Delta_{0,t}(S)
    =&u_t-l_t
    -\sum_{k\in S}r_{\min\{k,t\}}^{+}
    -\sum_{k\in J_t\setminus S}
    r_{\min\{k,t\}}^{-},
\end{aligned}
\end{equation}
for all $S\subseteq J_t$.

Enforcing $\Delta_{0,t}(S)\geq0$ for all
subsets of $J_t$ is equivalent to
\begin{equation}
    u_t-l_t
    \geq r_{t-1}^{\sigma}+r_t^{\nu},
    \quad \sigma,\nu\in\{+,-\},
\end{equation}
with $r_0^{\pm}=r_T^{\pm}=0$,
which establishes \eqref{eq:rhs_compatibility}.

\end{proof}

\section{Proof of Lemma~\ref{lem:physical_reformulation}}
\label{app:Individual_Flexibility}

\begin{proof}
Since $\alpha_t\geq0$ and
$v_t^{\min}(p_t)\leq v_t^{\max}(p_t)$,
the propagated energy interval is nonempty
before imposing the energy bounds at time $t$.
Its intersection with
$[\underline{E}_t,\overline{E}_t]$
is nonempty if and only if
\begin{subequations}
\label{eq:reachable_interval_condition}
\begin{gather}
    \alpha_t\mathcal{L}_{t-1}
    +v_t^{\min}(p_t)\leq\overline{E}_t,\\
    \alpha_t\mathcal{U}_{t-1}
    +v_t^{\max}(p_t)\geq\underline{E}_t.
\end{gather}
\end{subequations}

Recursively expanding the maximum and minimum
operators in \eqref{eq:energy_reachability}
yields
\begin{subequations}
\label{eq:expanded_reachability}
\begin{gather}
\begin{aligned}
    &\alpha_t\mathcal{L}_{t-1}+v_t^{\min}(p_t)\\
    &=
    \max_{1\leq s\leq t}
    \left\{
    H_{s-1,t}\underline{E}_{s-1}
    +\sum_{k=s}^{t}H_{k,t}v_k^{\min}(p_k)
    \right\},
\end{aligned}
\label{eq:expanded_reachability_lower}\\
\begin{aligned}
    &\alpha_t\mathcal{U}_{t-1}+v_t^{\max}(p_t)\\
    &=
    \min_{1\leq s\leq t}
    \left\{
    H_{s-1,t}\overline{E}_{s-1}
    +\sum_{k=s}^{t}H_{k,t}v_k^{\max}(p_k)
    \right\}.
\end{aligned}
\label{eq:expanded_reachability_upper}
\end{gather}
\end{subequations}

Therefore, \eqref{eq:reachable_interval_condition}
is equivalent to
\eqref{eq:projected_energy_constraints}
for all starting periods $s\leq t$.
The conclusion follows by induction from the
known initial energy state.
\end{proof}

\bibliographystyle{IEEEtran}
\bibliography{Ref}

\end{document}